\documentclass[conference,compsoc]{IEEEtran}

\ifCLASSOPTIONcompsoc
  \usepackage[nocompress]{cite}
\else
  \usepackage{cite}
\fi

\usepackage{tikz}
\usepackage{amsmath}
\usepackage{enumitem}
\usepackage{amsmath}
\usepackage{graphicx}
\usepackage{hyperref}
\usepackage{color,soul}
\usepackage{listings}
\usepackage{bm}
\usepackage{xspace} 
\usepackage[most]{tcolorbox}
\usepackage{xcolor}
\usepackage{tabularx}
\usepackage{threeparttable}
\usepackage[table]{xcolor}
\usepackage{array}
\usepackage{multirow}

\usepackage[T1]{fontenc}
\usepackage{inconsolata}

\newcommand\sname{FerroLens\xspace}
\soulregister{\sname}{0}

\definecolor{myFrameColor}{HTML}{bc4444}
\definecolor{myBgColor}{HTML}{E7BCBC}

\definecolor{darkgreen}{HTML}{012a63}
\definecolor{maroon}{HTML}{5c0000}
\definecolor{codepurple}{rgb}{0.58,0,0.82}
\definecolor{mygreen}{RGB}{56, 209, 92}
\definecolor{myyellow}{HTML}{e6be53}
\definecolor{myorange}{HTML}{e68b53}

\lstdefinelanguage{Rust}{
  keywords={
    abstract, as, async, await, become, box, break, const, continue, crate,
    dyn, else, enum, extern, false, fn, for, if, impl, in, let, loop, macro,
    match, mod, move, mut, override, priv, pub, ref, return, self, Self,
    static, struct, super, trait, true, type, typeof, unsafe, unsized, use,
    virtual, where, while, yield
  },
  keywordstyle=\color{myFrameColor}\bfseries,
  ndkeywords={
    bool, u8, u16, u32, u64, u128, usize, i8, i16, i32, i64, i128, isize,
    f32, f64, char, str, Option, Some, None, Result, Ok, Err, String, Vec
  },
  ndkeywordstyle=\color{maroon}\bfseries,
  sensitive=true,
  comment=[l]{//},
  morecomment=[s]{/*}{*/},
  commentstyle=\color{darkgreen}\itshape,
  stringstyle=\color{darkgreen},
  morestring=[b]",
}

\lstdefinestyle{mystyle}{   
    language=rust,
    numbers=left,
    stepnumber=1,
    numbersep=5pt,
    backgroundcolor=\color{white},
    showspaces=false,
    showstringspaces=false,
    showtabs=false,
    tabsize=2,
    captionpos=b, 
    breaklines=true, 
    breakatwhitespace=false,
    postbreak=\mbox{\textcolor{gray}{$\hookrightarrow$}\ },
    numberstyle=\tiny\color{gray!80},
    stringstyle=\color{codepurple}, 
    basicstyle=\ttfamily\small,
    keepspaces=true,                
    xleftmargin=11pt
}

\ifdefined\LaTeXML
\fi

\newtcolorbox{mybox}{
  size = small,
  width = \linewidth,                   
  before = \noindent,
  colframe = myFrameColor,
  colback= myBgColor!5!white,
  arc=2pt,
  boxrule=0.8pt
}

\newtcolorbox{mybox2}[1]{
  size = small,
  width = \linewidth,                   
  before = \noindent,
  before skip = 10pt plus 2pt minus 8pt,
  after skip = 10pt plus 2pt minus 8pt,
  colframe = myFrameColor,
  colback= myBgColor!5!white,
  fonttitle=\bfseries,
  title=#1,
  arc=2pt,
  colupper  = black,
  boxrule=0.8pt,
  fontupper = \small\raggedright
}

\usepackage{relsize}
\newcommand{\blueref}[1]{\textbf{\texttt{\&\textcolor{blue}{#1}}}}
\newcommand{\bluemutref}[1]{\textbf{\texttt{\&mut\textcolor{blue}{#1}}}}
\newcommand{\code}[1]{\mbox{\smaller[0.5]\textbf{\texttt{#1}}}}
\newcommand{\codeblue}[1]{\textbf{\texttt{\textcolor{blue}{#1}}}}

\begin{document}

\title{\sname: Detecting Flawed Safety Comments and Resulting Soundness Bugs in Rust-for-Linux}

\author{
Priya Govindasamy\textsuperscript{1},\enspace
Dylan Zueck\textsuperscript{1},\enspace
Yuan Tan\textsuperscript{2},\enspace
Joseph Bursey\textsuperscript{1},\enspace
Brian Kyle Le\textsuperscript{1}\\[1.5ex]
Ardalan Amiri Sani\textsuperscript{1},\enspace
Chengyu Song\textsuperscript{2},\enspace
Zhiyun Qian\textsuperscript{2}\\[2.5ex]
\small
  \textsuperscript{1}University of California, Irvine \\
  \small\textsuperscript{2}University of California, Riverside
}

\maketitle

\begin{abstract}
The Rust language's type system and ownership model guarantee memory safety, eliminating many classes of bugs at compile time. As a result, Rust is being adopted in critical system software, including the Linux kernel, which now supports writing kernel modules and drivers in Rust, under the name Rust-for-Linux (R4L).

Unfortunately, the aforementioned guarantees only apply to safe Rust code. However, safe Rust restricts certain operations that are necessary in the kernel, such as managing raw pointers and interacting with C code. As a result, in the Linux kernel, unsafe Rust code is used heavily for these operations. Since the compiler cannot guarantee the soundness of such code, developers are required to write down their reasoning for why the code is sound in the form of safety comments.
Unfortunately, as we will show, developers make mistakes in their reasoning, resulting in flawed safety comments, which can result in soundness bugs.

In this paper, we introduce a tool named \sname, which searches R4L's codebase for flawed safety comments as well as soundness bugs that can result from them. \sname has already found 391 flawed comments.
Additionally, it has helped us detect 26 soundness bugs in the kernel.

\end{abstract}

\section{Introduction}

Over the years, numerous memory safety vulnerabilities have been discovered in
the Linux kernel\cite{LinuxCVETracker, NVD-Linux-CVEs}.
These vulnerabilities include buffer overflows, use-after-free errors, data races, and null pointer dereferences.
They can be exploited by attackers to gain elevated privileges, execute arbitrary code, or crash the system.

The Rust-for-Linux\cite{rust-for-linux} (R4L) project aims to address these concerns by rewriting parts of the kernel in Rust.
Rust provides strong memory safety guarantees through its type system and ownership model, which enforce strict rules at compile time to prevent common memory-safety bugs.
Moreover, since these bugs are mostly prevented at compile time and without the need for garbage collection, Rust does not compromise performance.
R4L is being increasingly integrated into the Linux kernel. For example, support for writing kernel modules and drivers in Rust is now merged into mainline Linux.

Unfortunately, the aforementioned guarantees only apply to safe Rust code, and R4L heavily relies on unsafe Rust code for two reasons.
First, Rust and C need to interoperate closely since the vast majority of the kernel is still in C. Calling a C function from Rust and vice versa requires the use of unsafe Rust code.
Second, developers may need to use some operations that are not possible using only safe Rust, e.g., accessing hardware or DMA-accessible memory.

The downside of using unsafe Rust code is that the compiler cannot reason about the soundness of these operations.
Therefore, the use of unsafe code can result in \textit{soundness bugs}, which can lead to undefined behavior and hence memory safety issues.
For example, the Rust compiler generally ensures that references to objects live only as long as the object itself. However, through the use of unsafe code, it is possible to hold on to and use a raw pointer or reference to the object even after the object it refers to has been dropped, leading to a use-after-free.

To prevent soundness issues, given that the compiler cannot reason about unsafe code, R4L requires developers to reason about safety themselves and write down their reasoning in natural language in the form of \textit{safety comments}.
Safety comments are documentation notes that explain the reasoning, conditions, and invariants required for unsafe code to be sound. They guide future maintainers and reviewers in understanding why the unsafe code is sound and what assumptions must hold to avoid unsoundness.

A key insight we have in this paper is that these comments may not always be correct or contain all the necessary information. Developers can make mistakes in their reasoning, and comments can fall out of sync with the code. This can result in flawed comments, comments that do not accurately reason about the unsafe code that they document.
Such flawed comments could mislead users of the unsafe code, leading to soundness bugs.

Based on this insight, we build and present a pipeline leveraging LLMs, also known as an LLM harness, called \sname, that tries to identify flawed safety comments and the soundness bugs that can result from them.
\sname starts by analyzing all safety comments in the kernel to find flaws.
We discuss how our harness tries to improve precision, reducing the manual effort needed to verify its reports.
To find soundness bugs, we then perform two additional analyses using \sname.
First, we try to see if incomplete safety comments could be fixed by just adjusting the comments themselves without requiring code changes.
If not, this could imply the presence of a soundness bug. Second, we perform a caller analysis to see if any of the callers of unsafe functions with incomplete safety comments might be violating the preconditions missed in the comment, which is unsound.

We use \sname on kernel versions 6.15-rc6 and 7.1-rc1 (the rust-next branch).
In total, we analyzed 3729 safety comments and found 391 flawed comments. 383 of these did not contain all the necessary details to justify the use of unsafe code, 12 of these contained unnecessary information, and 10 of these contained incorrect information. 

With the help of \sname, we also uncovered 26 soundness bugs in the kernel. The soundness bugs we detected can lead to well-known memory-safety problems such as use-after-free, type confusion, and uninitialized memory reads. We also found Rust-specific issues like overlapping mutable references and incorrectly marking certain types as thread-safe. Note that these bugs are not currently reachable from userspace and are unlikely targets for exploitation. Nevertheless, these latent bugs have the potential to become exploitable targets if left undiscovered, given the increasing pace of development in R4L.

We invest a significant amount of effort in reporting these bugs to the Linux community.
To ensure high quality reports, we spend a lot of time manually analyzing the bug and developing PoCs and patches.
So far, we have reported 15 of these bugs, 14 of which have been confirmed, and we are in the process of reporting the rest. Moreover, 5 of our patches have already been accepted to be applied to the kernel, another 7 are under review, and 2 were not selected (although the bugs were confirmed).

As mentioned, \sname finds flawed safety comments and uses them in additional analyses to find soundness bugs.
It is however important to note that the detected flaws, even if they do not result in soundness bugs, are important on their own and need to be fixed.
Therefore, we regard them as important outputs of \sname (and not just intermediate results used for finding soundness bugs).
This is because flawed comments, if not fixed, could result in soundness bugs in the future, for example, when new code ends up calling and using an unsafe function.

Through extensive evaluation, we find that \sname has high precision (81.23\%) as well as high recall when used with a recent model (up to 73.9\%). We also find that it has low cost of about 0.17\$ per analyzed comment, with about 20 minutes of manual effort needed to verify the results. Therefore, we believe that \sname can be used as tool by developers to assist them in writing complete safety documentation and preventing soundness bugs.

\section{Background} \label{section:background}

\subsection{Rust Safety Model}

Rust's safety model is built around the concepts of ownership, borrowing, and lifetimes. 

\textbf{Ownership:} 
The ownership system guarantees that each object has an owner and that there can be only one owner at a time. By default, when the owner of the object goes out of scope, the object is dropped.

\textbf{Move and Borrow:}
In Rust, ``moving'' refers to the transfer of ownership of a value from one variable to another. An object is moved when it is consumed by another variable or passed to a function as an argument or returned to the calling function.

Once moved or borrowed, the object can no longer be modified by the original owner. To access an object without taking ownership of it, Rust introduces the concept of borrowing. This allows objects to be passed by reference. By default, the compiler statically guarantees that references always point to valid objects and follow aliasing rules. 

There are two types of references or ``borrows'': immutable and mutable. Immutable references (\blueref{T}) allow reading from an object without modifying it. Mutable references (\bluemutref{T}) allow for modification of the object. Rust allows multiple immutable references to the same object at the same time, but only one mutable reference can be in use at a time, and it cannot coexist with any other mutable or immutable references. These rules prevent data races by ensuring that no two parts of code can simultaneously read and write to the same memory location.

\textbf{Lifetimes:}
Every reference in Rust has a lifetime, which defines the scope during which the borrow is valid. The compiler ensures that all references to an object are dropped before the owner goes out of scope and the object is freed. This prevents dangling references.

\subsubsection{Unsafe Rust}
Rust's safety model restricts the expressiveness of the language, making some operations impossible (e.g., sharing mutable data between threads and changing CPU configuration registers). In order to overcome this, Rust introduces the \code{unsafe} keyword. With the \code{unsafe} keyword, programmers are allowed to perform certain additional operations such as dereferencing raw pointers and calling non-Rust external functions.

However, the compiler cannot check the safety of the operations in unsafe code. It is up to the programmer to ensure that they do not cause undefined behavior. 

There are three ways in which unsafe code may be written:

\begin{itemize}[topsep=1pt,parsep=1pt]
    \item \textbf{unsafe blocks:} Developers may directly use unsafe Rust by creating a code block labeled with the keyword \code{unsafe}.
    
    \item \textbf{unsafe functions:} Developers may label Rust function definitions with the \code{unsafe} keyword to indicate that the function may perform some unsafe operation. 
    
    \item  \textbf{unsafe traits:} A Rust trait describes an abstract interface that types may implement. A trait may be declared unsafe if implementations of the trait must satisfy some property that the compiler cannot check and that unsafe code may rely on. An implementation of an unsafe trait must be marked unsafe.
    The programmer must ensure that the implementation satisfies the trait’s invariant, as the compiler cannot automatically check this \cite{evans2020rust}. 
\end{itemize}

It is generally considered idiomatic for the developer to leave safety comments around unsafe blocks to justify why they think those operations should not cause any issues. These comments serve as hints to readers of the code to help them reason about the safety of the unsafe code. In the case of unsafe functions, programmers may leave safety comments detailing the conditions under which it is safe to call those functions. For unsafe traits, safety comments may document the conditions that implementers of specific methods must satisfy as well as the conditions required for the methods themselves to be called safely.

In the context of the Linux kernel, developers are \textit{required} to add safety comments around all unsafe blocks, functions, and traits. This is used as a form of documentation to ensure that developers understand the conditions required for the safety of unsafe code. 

\subsubsection{Undefined Behavior and Unsoundness}
Undefined behavior occurs when a program performs some operation for which the programming language's specification provides no requirements or guarantees. For example, undefined behavior can occur due to dereferencing a null pointer, causing a data race, use-after-free, etc. As mentioned earlier, certain Rust specific issues, like having multiple mutable references in use, or incorrectly marking types as thread-safe can also lead to undefined behavior.

Unsoundness is the potential cause of undefined behavior in Rust and is a property of an API. A soundness bug occurs when safe Rust can be used to trigger undefined behavior, or when it is possible to trigger undefined behavior using unsafe code while satisfying its safety requirements, which are documented in safety comments.

\subsection{Send and Sync}
Send and Sync are unsafe traits that capture thread-safety.
A type is Send if it is safe to send it to another thread. 
A type is Sync if it is safe to share between threads (\textbf{\texttt{\textcolor{blue}{T}}} is Sync if and only if \textbf{\texttt{\&\textcolor{blue}{T}}} is Send).

Send and Sync are marker traits, meaning that they have no associated items like methods. 
They are also automatically derived traits, meaning that if a type is composed entirely of Send or Sync types, then by default, it also implements Send or Sync. Note that almost all primitive types are Send and Sync. However, raw pointers are neither Send nor Sync. In the context of the kernel, many Rust types are wrappers around already defined C types, so they may contain raw pointers. For these types, the Send and Sync traits need to be explicitly implemented. Incorrectly implementing these traits can cause undefined behavior.

\subsection{Motivating Example}

Inconsistencies between the safety comments and the code can be indicative of unsound behavior. For example, consider CVE-2025-68260, the first CVE found in Rust code in the Linux kernel. This CVE, a race condition leading to data corruption, was present in the Rust implementation of the Android binder driver, a kernel module that enables processes and system services to communicate.

 To understand this, let us more closely examine the vulnerability. Consider a client process and a service process that communicate periodically. The client process wishes to be notified when the service process dies. To do this, the service process's binder node maintains a \code{death\_list}. The \code{death\_list} contains the \code{NodeDeaths} of the clients that want to be notified on the service process' death.

 When the service process dies, a function called \code{Node::release} is invoked, which iterates through the \code{death\_list}, consumes the \code{NodeDeaths} and sends out notifications to the corresponding client processes. Listing~\ref{listing:release} shows the main steps performed, in safe code, in this function, which are:

 \begin{itemize}[topsep=1pt,itemsep=1pt,parsep=1pt]
     \item Take the lock (line 2)
     \item Move all items from \code{death\_list} to a local list on the stack. (line 4)
    \item Drop the lock (line 5)
    \item Iterate through the local list and process items (lines 6-8)
 \end{itemize}

 \begin{lstlisting}[float=h, caption={Snippet of Node::release().}, label={listing:release}]
pub(crate) fn release(&self) {
    guard = self.owner.inner.lock();
    . . .
    let death_list = core::mem::take(&mut self.inner.access_mut(&mut guard).death_list);
    drop(guard);
    for death in death_list {
        death.into_arc().set_dead();
    }
}

\end{lstlisting}
 \begin{lstlisting}[float=h, caption={Snippet of NodeDeath::set\_cleared().}, label={listing:set_cleared}]
pub(crate) fn set_cleared(self: &DArc<Self>, abort: bool) -> bool {
    // . . .

    // SAFETY: A `NodeDeath` is never inserted into the death 
    // list of any node other than its owner, so it is either 
    // in this death list or in no death list.
    unsafe { node_inner.death_list.remove(self) };

    // . . .
}
\end{lstlisting}

 On the other hand, if a client process wishes to stop watching the service process, a function named \code{NodeDeath::set\_cleared} is called, which simply removes the client process's \code{NodeDeath} from the \code{death\_list}. This function is shown in Listing~\ref{listing:set_cleared}. The main unsafe operation performed here is the removal of \code{NodeDeaths} from the \code{death\_list}. This is justified by the safety comment (lines 4-6) which states that ``the \code{NodeDeath} is never inserted into the \code{death\_list} of any node other than its owner, so it is either in this death list or in no death list.'' However, this claim is false, since \code{Node::release} moves the \code{NodeDeath} into a local list. Therefore, if both \code{Node::release} and \code{NodeDeath::set\_cleared} are called concurrently, it can lead to a race condition where \code{set\_cleared} can modify the pointers of elements in the \code{death\_list} while \code{Node::release} is iterating through the \code{death\_list}, leading to data corruption.

Thus, we observe that a mismatch between the safety comments and the actual code could be indicative of unsound behavior.

\section{Categorization of Safety Comments} \label{section:categorization-short}

We observe four main types of safety comments and introduce the following terminology to describe them: Type 1: Safety Preconditions, Type 2: Safety Assertions, Type 3: Invariants, and Type 4: Invariant Assertions.

\begin{itemize}[topsep=1pt,itemsep=1pt,parsep=1pt]
\item {\bf Safety Preconditions} state constraints that must be satisfied for an operation to occur safely. Unsafe functions use these types of comments to communicate safety requirements to their callers. By documentation convention, these are titled with `\# Safety'.

\item {\bf Safety Assertions} state that an operation will be safe and point out the reason why it is so. These are used before unsafe blocks. By documentation convention, these are titled with `// SAFETY'.

\item {\bf Invariants} are used to document types in Rust. They play an important role in describing the internal consistency rules of Rust types. 
The programmer must ensure that the implementation of a type satisfies its invariants, since the compiler cannot automatically check this. Additionally, these comments may detail the invariants that unsafe traits must implement. By documentation convention, these are titled with `\# Invariant'.

\item {\bf Invariant Assertions} are comments that are titled with `// INVARIANTS', and are used right before performing an operation that manipulates the type to explain why it does not break the invariants mentioned in `\# Invariants' comments (or why it is okay to temporarily break the invariants).
\end{itemize}

We further study the safety preconditions and invariants in kernel version 6.15-rc6 to identify subcategories of comments based on the type of guarantee that was required for specific unsafe code to be sound and specific types to be implemented correctly. We refer the reader to Appendix~\ref{section:appendix_a} for a discussion of these subcategories.

\section{Types of Flawed Safety Comments} \label{section:flawed-comments}

A flawed safety comment does not accurately reason about the unsafe code that it documents. We find that there are different ways in which a safety comment could be flawed. All of these flaws create mismatches between the code and its safety documentation. 

There are three types of flaws:

\begin{itemize}
    \item \textbf{{\em Incomplete} comments:} These comments do not contain all the necessary details to justify the soundness of unsafe code. In the case of safety preconditions, {\em incomplete} comments are particularly dangerous since they do not cover all the necessary conditions that callers of unsafe functions need to be aware of. Developers may call the function incorrectly, leading to undefined behavior. In the case of other types of safety comments, {\em incomplete} comments remain an important issue. If the surrounding code changes in the future, the soundness of the unsafe code may rely on assumptions that may have changed since they were not documented.
    \item \textbf{{\em Unnecessary} comments:} These comments contain additional justifications or conditions for unsafe code that are not required for soundness. Although they might indicate a mismatch between the code and the comments, they are unlikely to indicate a soundness issue.
    \item \textbf{{\em Wrong} comments:} These comments make claims that do not actually hold true in the code. These are dangerous and indicative of potential undefined behavior.
\end{itemize}

{\em Incomplete} and {\em unnecessary} flaws can apply to all the types of comments we discussed previously: safety preconditions, safety assertions, invariants, and invariant assertions. {\em Wrong} flaws can apply only to safety assertions and invariant assertions. In the case of safety preconditions, they cannot be wrong, in the sense that they cannot state inaccurate information. They can only state specific requirements. If a caller does not meet these requirements, then it is the caller that is incorrect. Similar logic applies for invariants.

The types of flaws and the types of safety comments they apply to are summarized in Table~\ref{table:flawed-comment-types}. This table also includes the labels for the various types of flawed comments that we use in the remainder of this paper.

\begin{table}
    \centering
    \small
    \renewcommand{\arraystretch}{1.2}
    \caption{Types of Flawed Safety Comments.
    }

    \begin{tabularx}{\linewidth}{|
  >{\hsize=1.2\hsize\centering\arraybackslash}X|
  >{\hsize=0.9\hsize\centering\arraybackslash}X|
  >{\hsize=1.0\hsize\centering\arraybackslash}X|
  >{\hsize=0.9\hsize\centering\arraybackslash}X|
  >{\hsize=1.0\hsize\centering\arraybackslash}X|
}
    \hline
    & Safety Precondition & Safety Assertion & Invariant & Invariant Assertion \\
    \hline
    Incomplete &  Inc-SP & Inc-SA & Inc-I & Inc-IA\\
    \hline
    Unnecessary & Un-SP &  Un-SA &  Un-I &  Un-IA\\
    \hline
    Wrong &  &  Wrg-SA &  & Wrg-IA \\
    \hline
    
    \end{tabularx}

    \label{table:flawed-comment-types}
\end{table}

\section{\sname} \label{section:workflow}

\begin{figure}[h]
    \centering
    \includegraphics[width=\linewidth]{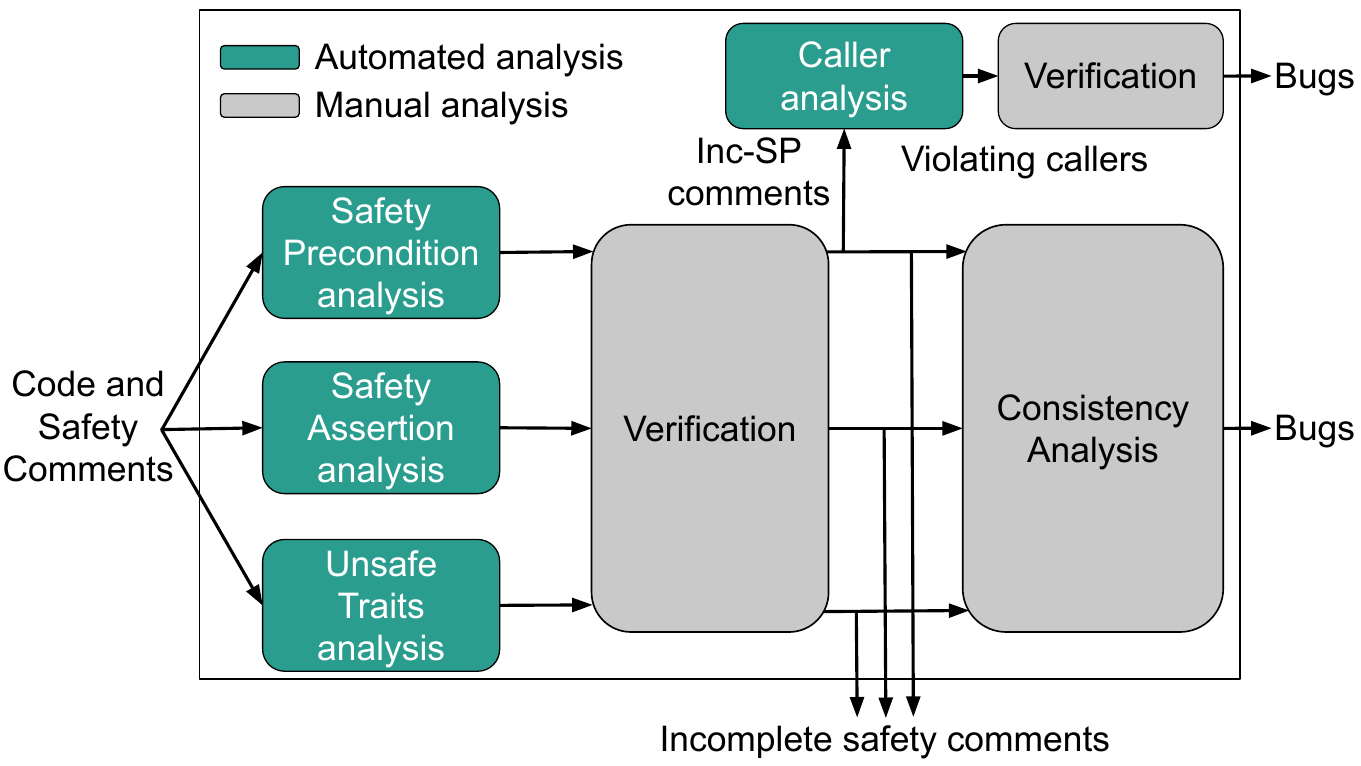}
    \caption{\sname workflow.}
    \label{fig:workflow}
\end{figure}

We develop \sname as an LLM harness to detect flawed safety comments and their resulting soundness bugs.
Figure~\ref{fig:workflow} illustrates the workflow of \sname. 

\subsection{Detecting Flawed Safety Comments}

To find flawed safety comments, \sname reasons about whether unsafe code can cause undefined behavior, given that the conditions mentioned in the safety comments and relevant invariants hold true. We use Codex with GPT-5.4 for this purpose and allow it read access to the entire kernel source code. If the LLM reports that a comment is flawed, we manually verify the report.

While we use GPT-5.4 for the majority of our analysis, we also test GPT-5.6-Sol and GPT-6-Sol on a limited subset of comments to understand how changing the model affects the analysis. This is discussed in \S\ref{subsection:recall}. In general, we find that newer models are able to detect more flawed comments.

We initially started by directly prompting the LLM to determine whether the safety comment for a specific unsafe block was enough to justify its sound execution. We found that these prompts produced a large number of false positives. This is discussed and evaluated in detail in \S\ref{subsection:initial-prompt}. The main reason for these false positives was that the LLM was considering only the safety comment in isolation and ignoring other safety documentation. Reasoning about safety comments requires taking into consideration other safety comments, such as invariants for relevant types and relevant safety preconditions. Therefore, we updated the prompts to reflect this.

This approach, which we use in our harness, leads to fewer false positives. It, however, results in more false negatives. Despite this, we choose this approach since, for analyzing comments at scale, high precision is more important. Too many false positives can reduce the reliability of the tool and increase the manual effort necessary to verify the output. Furthermore, as demonstrated in \S\ref{subsection:recall}, we find \sname's recall with GPT-5.4 to be acceptable.

\underline{\textbf{Workflow:}}
We scan the entire kernel source for safety comments in .rs files using regular expressions. We focus on detecting {\em incomplete} safety comments. As discussed in \S\ref{section:flawed-comments} we believe incomplete comments to be an important issue that affects the soundness of the code.

Note that we do not focus on detecting {\em Unnecessary} safety comments since they are unlikely to indicate unsoundness. 
We do not focus on detecting {\em Wrong} safety comments either, since these likely require more sophisticated analysis to actually determine the state of certain variables at different points in the code. Additionally, since a large portion of the Rust code in the kernel interfaces with C, the analysis will likely need to be multilingual. Regardless, we still find several unnecessary and wrong comments (i.e., Un-SP, Un-SA, and Wrg-SA flawed comments) as a result of our analyses to detect Inc-SP and Inc-SA flawed comments.
Moreover, we also do not detect any flaws in invariants and invariant assertions. Any operations that can cause unsoundness arise from unsafe code, which should already be documented by safety assertions and preconditions. Therefore, we do not focus on invariant-related comments.

\textbf{Detecting Inc-SP flawed comments:} To detect Inc-SP flawed comments, we provide a safety precondition and its location in the code and ask the LLM to assume that the conditions mentioned in the safety preconditions, as well as the invariants for relevant data types, hold true. Under these assumptions, the LLM must determine whether the unsafe function associated with that safety precondition can be executed safely.  

\textbf{Detecting Inc-SA flawed comments:}
To detect Inc-SA flawed comments, we provide a safety assertion and its location in the code and ask the LLM to assume that the conditions mentioned in the corresponding safety assertion, safety preconditions, if any, and invariants for relevant data types hold true. Under these assumptions, the LLM must determine whether the unsafe block associated with that safety assertion can be executed safely.

\textbf{Analyzing unsafe traits:} 
We observe that, for traits, the completeness of safety documentation depends not only on comments documenting the trait's definition, but also on the various implementations of the trait. A trait should be marked unsafe if implementations of the trait are required to uphold some property which the compiler cannot check. Traits generally contain multiple safety comments. The trait definition's safety documentation generally contains a set of requirements that implementers of the trait must satisfy. In addition to this, trait method definitions may have their own safety preconditions. Implementations of the trait may likewise have their own safety preconditions and assertions. The soundness of an unsafe trait depends on all of these comments, and we must check all of them to determine whether the trait's safety documentation is complete. This is in contrast to unsafe functions and unsafe blocks, where the completeness of safety documentation can be checked relatively locally. Therefore, to analyze unsafe traits, we must check not only the definition of the trait but also implementations of the trait. This requires a separate analysis. Here we ask the LLM to assume that the conditions specified in the safety preconditions of the trait, its methods, and implementations of those methods, as well as relevant type invariants, hold. Under these assumptions, the LLM must determine whether the trait methods can be called safely without causing undefined behavior. This analysis can reveal Inc-SP and Inc-SA flaws.

\textbf{Verification:}
We manually verify any reports where the LLM declares that a comment is flawed. Each verification is performed by a single author. In cases where it was not clear whether a comment was flawed or not, there was discussion with another author.

\subsection{Detecting Soundness Bugs}

To detect soundness bugs, we perform two subsequent analyses on the detected flawed safety comments.

\textbf{Consistency analysis:}
First, we analyze each flawed comment to see if it can be fixed by simply updating the comment. 
The rationale is that if the flawed comment cannot be fixed on its own (meaning it requires code changes as well), there is a good chance that there is a soundness bug. For example, to read from a memory location, it needs to be initialized. A comment that fails to mention this is a flawed comment that could be fixed by simply adding the necessary condition. However, if we find that the memory location may not be initialized in practice, fixing only the comment doesn't remedy the situation, indicating that a soundness bug is present.

For each flawed comment, we identify how to fix it, i.e, what comments need to be added/removed to have the full set of necessary safety requirements, as well as any code fixes if necessary. In the case of Inc-SP comments, any missing preconditions we identify are also used in the subsequent Caller analysis, which we discuss next.

Note that not every case where a code change would be necessary proves the existence of a soundness bug. Sometimes code changes are necessary to fix functional incorrectness problems, where the code does not function as intended, although the behavior is defined and does not lead to any memory-safety issues. Additionally, sometimes invariants or assumptions of certain types might be temporarily broken, although again, it may not lead to any memory-safety problems. However, as a general rule of thumb, our heuristic works well and we find that we are able to detect several soundness bugs using this method.

We currently perform the consistency analysis manually, although we believe this can be automated eventually. 

\textbf{Caller analysis:}
Second, we have the LLM analyze the in-tree callers of unsafe functions and determine if they satisfy all the necessary requirements. To do so, we query the LLM with the name and code location of the unsafe function and ask it to determine if there are any callers that potentially violate the unsafe function's preconditions, and if so, whether the precondition is a documented precondition or one of the missing preconditions we had identified in the earlier analysis. Again, we manually analyze the results to ensure their correctness to the best of our knowledge. 

If we find an unsafe function with a caller that could violate its safety precondition, it does not immediately imply a soundness bug. We identify the following possibilities:\\
1. The caller does not ensure that the necessary precondition is upheld in the code, even if it is not explicitly violated currently. Such callers have the potential to violate preconditions in the future, as more users of the code are added. These are not currently soundness bugs, but represent a risk of soundness bugs in the future. For example, an unsafe function may be called by a public function without enforcing the unsafe function's preconditions. Although the public function may not have any users currently, future users can easily violate the unsafe function's preconditions, leading to undefined behavior.\\
2. The caller violates a precondition with an Un-SP flaw. Since the precondition is unnecessary, violating it does not lead to a soundness bug. This case is possible only if the caller violates documented preconditions, since all the missing preconditions we identify are necessary for soundness.\\
3. The caller violates a necessary precondition, leading to a soundness bug.

As a result of this analysis, we also aim to understand whether missing preconditions have a higher chance of being violated compared to preconditions that are explicitly documented.

\section{Flaws Detected by \sname} \label{section:results-flaws}

In this section, we describe the results of \sname's analyses to detect flawed comments.
We begin by discussing the Inc-SP and Inc-SA flawed comments detected by \sname in \S\ref{subsection:inc-flaws}. Although this analysis did not specifically attempt to detect other types of flawed comments, we still found instances of Un-SP, Un-SA, and Wrg-SA flaws. These are presented in \S\ref{subsection:other-flawed-comments}. 

\subsection{Incomplete Comments} \label{subsection:inc-flaws} 

We use \sname on kernel versions 6.15-rc6 and 7.1-rc1 (the rust-next branch). In kernel version 6.15-rc6, we tested 176 safety preconditions, 939 safety assertion comments, and 28 unsafe traits. In kernel version 7.1-rc1, we tested 368 safety preconditions, 2246 safety assertions, and 40 traits. The results of our analysis to detect Inc-SP and Inc-SA flawed comments and insufficiently documented traits are given in Table~\ref{tab:incompleteness-analysis} and Table~\ref{tab:incompleteness-analysis-traits} respectively. 

\begin{table}
    \centering
    \small
    \renewcommand{\arraystretch}{1.2}
    \caption{Results of the analysis to detect Inc-SP and Inc-SA flawed safety comments.}
    \begin{tabular}{|c|c|c|}
       \hline
         & v16.5-rc6 & v7.1-rc1 \\
        \hline
        \multicolumn{3}{|l|}{\textbf{Safety Preconditions}}  \\
        \hline
        Preconditions analyzed & 176 & 368 \\
        \hline
        Inc-SP flaws & 25 & 120\\
        \hline

        \multicolumn{3}{|l|}{\textbf{Safety Assertions}}  \\
        \hline
        Assertions analyzed & 939 & 2246 \\
        \hline
        Inc-SA flaws & 42 & 196\\
        \hline

        \end{tabular}
    \label{tab:incompleteness-analysis}
\end{table}

\begin{table}
    \centering
    \small
    \renewcommand{\arraystretch}{1.2}
    \caption{Results of the analysis to detect insufficiently documented traits.}
    \begin{tabular}{|c|c|c|}
       \hline
        & v16.5-rc6 & v7.1-rc1 \\
        \hline
        Traits analyzed & 28 & 40 \\
        \hline
        Insufficient documentation & 5 & 6\\
        \hline
        
    \end{tabular}
    \label{tab:incompleteness-analysis-traits}
\end{table}

As mentioned previously, Inc-SP and Inc-SA flawed comments are a potential source for unsound behavior.
Consider the example in Listing~\ref{listing:seq_file}. It shows part of the file operations implementation for \code{DebugFS}. \code{write} and \code{writer\_act} are two unsafe functions intended to be invoked by C code. \code{write} handles a userspace write to a read-write text \code{DebugFS} file. \code{writer\_act} is used to print the private data stashed in a \code{seq\_file} to that \code{seq\_file}.

\code{writer\_act} calls \code{SeqFile::from\_raw} to cast the C-provided \code{seq\_file} pointer to a Rust reference to \code{SeqFile} (line 14). The safety precondition for \code{SeqFile::from\_raw} states that "the \code{struct seq\_file} is not accessed from any other thread". This requirement is not stated in the safety preconditions for \code{writer\_act}, meaning that this precondition has an Inc-SP flaw. Moreover, \code{write} can be invoked concurrently with \code{writer\_act} and also access the \code{seq\_file}, thus violating that safety precondition. \code{write} also creates a mutable reference to \code{SeqFile} (line 32). If both references exist concurrently, that is a violation of Rust's aliasing rules and is unsound.  

Note that despite this, there is no conventional data race here. Both functions read from the \code{private} field of \code{seq\_file}. \code{writer\_act} modifies other fields of the \code{SeqFile} but these are not read by \code{write}. Nevertheless, this is unsound, and shows how undocumented safety requirements may go unnoticed.

\begin{lstlisting}[caption={Snippet of File operations impl. for DebugFS.}, label={listing:seq_file}]
/// # Safety
///
/// `seq` must point to a live `seq_file` whose private data is a valid pointer to a `T` which may
/// not have any unique references alias it during the call.
unsafe extern "C" fn writer_act<T: Writer + Sync>(
    seq: *mut bindings::seq_file,
    _: *mut c_void,
) -> c_int {
    // SAFETY: By caller precondition, this pointer is valid pointer to a `T`, and
    // there are not and will not be any unique references until we are done.
    let data = unsafe { &*((*seq).private.cast::<T>()) };
    // SAFETY: By caller precondition, `seq_file` points to a live `seq_file`, so we can lift
    // it.
    let seq_file = unsafe { SeqFile::from_raw(seq) };
    seq_print!(seq_file, "{}", WriterAdapter(data));
    0
}
....
/// # Safety
///
/// `file` must be a valid pointer to a `file` struct.
/// The `private_data` of the file must contain a valid pointer to a `seq_file` whose
/// `private` data in turn points to a `T` that implements `Reader`.
/// `buf` must be a valid user-space buffer.
pub(crate) unsafe extern "C" fn write<T: Reader + Sync>(
    file: *mut bindings::file,
    buf: *const c_char,
    count: usize,
    _ppos: *mut bindings::loff_t,
) -> isize {
    // SAFETY: The file was opened with `single_open`, which sets `private_data` to a `seq_file`.
    let seq = unsafe { &mut *((*file).private_data.cast::bindings::seq_file>()) };
    // SAFETY: By caller precondition, this pointer is live and points to a value of type `T`.
    let data = unsafe { &*(seq.private as *const T) };
    read(data, buf, count)
}
\end{lstlisting}

Additionally, we find that some comments have more than one type of flaw. This will be demonstrated more clearly in the following subsection. Because of this overlap between {\em incomplete} and other types of flawed comments, we find a total of 391 flawed comments. We plan on reporting the flawed comments we found to kernel developers, with emphasis on Inc-SP comments, as these have higher likelihood of leading to soundness bugs.

\subsection{Other Flawed Comments} \label{subsection:other-flawed-comments}

We found 22 comments that were {\em unnecessary} or {\em wrong}. We found these flawed comments as a result of our manual analysis of \sname's reports, by reading the LLM's reasoning. The numbers of such comments that we found are listed in Table~\ref{tab:incorrect-comments}.

\begin{table}[h]
    \centering
    \small
    \renewcommand{\arraystretch}{1.2}
    \caption{Incorrect Comments.}
    \begin{tabular}{|c|c|c|}
       \hline
         & v16.5-rc6 & v7.1-rc1 \\
        \hline
        \multicolumn{3}{|l|}{\textbf{Safety Preconditions}}  \\
        \hline
        Preconditions analyzed & 176 & 368 \\
        \hline
        Un-SP Flaws & 0 & 7\\
        \hline
    
        \multicolumn{3}{|l|}{\textbf{Safety Assertions}}  \\
        \hline
        Assertions analyzed & 939 & 2246 \\
        \hline
        Un-SA Flaws & 2 & 3\\
        \hline
        Wrg-SA Flaws & 0 & 10\\
        \hline
        \textbf{Total} & \textbf{2} & \textbf{20}\\
        \hline
       
    \end{tabular}
    \label{tab:incorrect-comments}
\end{table}

One of the main reasons for this was incorrect function/variable names. Our hypothesis for this is that sometimes developers copy-paste similar code but forget to update the safety comments.

For example, consider the snippet in Listing~\ref{listing:incorrect-file}. The \code{File} and \code{LocalFile} types are wrappers around the kernel's \code{struct file}. A \code{LocalFile} represents a \code{File} that is not known to be thread-safe. Both types have similar methods in their implementations. The \code{from\_raw\_file} method for both types tries to cast a pointer to a \code{struct file} into a \code{File} or \code{LocalFile} reference (lines 12 and 26). The safety assertions for both claim that this is safe to do because \code{File} is \code{repr(transparent)} and therefore has the same memory layout as \code{struct File}. This does make the cast safe for \code{File::from\_raw\_file}. However, this justification does not apply to \code{LocalFile::from\_raw\_file}. The comment justifies a cast to \code{File} but the code performs a cast to \code{LocalFile}. Moreover, \code{struct LocalFile} is not marked as \code{repr(transparent)} so even if the assertion correctly referred to LocalFile, it would be overall incorrect. 

\begin{lstlisting}[caption={Snippet of Rust's LocalFile implementation.}, label={listing:incorrect-file}]
#[repr(transparent)]
pub struct File {
    inner: Opaque<bindings::file>,
}
...
impl File {
...
     pub unsafe fn from_raw_file<'a>(ptr: *const bindings::file) -> &'a File {
        // SAFETY: The caller guarantees that the pointer is not dangling and stays valid for the
        // duration of 'a. The cast is okay because `File` is `repr(transparent)`.
        ...
        unsafe { &*ptr.cast() }
    }
}
...
pub struct LocalFile {
    inner: Opaque<bindings::file>,
}
...
impl LocalFile {
...
    pub unsafe fn from_raw_file<'a>(ptr: *const bindings::file) -> &'a LocalFile {
        // SAFETY: The caller guarantees that the pointer is not dangling and stays valid for the
        // duration of 'a. The cast is okay because `File` is `repr(transparent)`.
        ...
        unsafe { &*ptr.cast() }
    }
}

\end{lstlisting}

This assertion has both Inc-SA and Un-SA flaws. It misses the necessary justification that \code{LocalFile} is \code{\#[repr(transparent)]} and it provides an unnecessary justification that \code{File} is \code{repr(transparent)}.

Next, let us look at an example of an Un-SP flawed comment. The \code{Init::\_\_init} function constructs an item \codeblue{T} directly in the provided buffer, named \code{slot}. Its precondition states that \code{slot} is a valid pointer to uninitialized memory. The concern with this precondition seems to be that if \code{slot} pointed to an initialized object, \code{Init::\_\_init} would replace it without running the object's destructor. However, we can think of this precondition as unnecessary in the sense that this condition does not always need to hold true in order to prevent undefined behavior. For example, if \code{slot} pointed to a \codeblue{u32}, there would be no problem with directly initializing a new item \codeblue{T} in its place. Thus we see that this precondition documents requirements that are too strong. We also find an in-tree caller of the \code{Init::\_\_init} function that passes initialized data in \code{slot} without causing undefined behavior, demonstrating that the precondition has an Un-SP flaw.

The numbers presented here are likely lower than the actual numbers of such flawed comments present in the kernel.  \sname does not specifically look for comments with these types of flaws. We find these flawed comments as a byproduct of our earlier analysis.

\section{Soundness Bugs Detected by \sname}
\label{section:results-unsoundness}

We describe the results of our search to find soundness bugs using \sname in this section. In \S\ref{subsection:bugs} we discuss the results of the Consistency analysis and one of the soundness bugs uncovered by \sname.
Next, in \S\ref{subsection:caller-analysis} we discuss our findings from the caller analysis.

As a result of these analyses, we have detected a total of 26 soundness bugs. We have reported 15 of these bugs and have received confirmations for 14 of them. We have not received confirmations for 1 of the reported bugs yet since we reported it recently and are still waiting for maintainer feedback. We are in the process of reporting the remaining bugs that we found to the kernel community. 

Also note that 4 of the soundness bugs were fixed in kernel versions that came after those that we tested \sname on, before \sname found them. It is possible that the LLM saw the fixes for these bugs online before detecting them. 1 of the fixes was incidental due to other changes. The corresponding bug was not specifically mentioned in the commit that fixed it. Hence, we think that for this bug at least, it is unlikely that the model detected the bug based on the fix.

In addition to these soundness bugs, as a by-product of our analyses, we also uncovered 4 correctness bugs. These are defects where a program does not perform as intended. This may result in a wrong result or otherwise incorrect behavior such as deadlock, but likely has no security impact. We emphasize that these are not a focus of our analysis.

\subsection{Bugs Detected by Consistency Analysis} \label{subsection:bugs}

Through the Consistency analysis, we found 23 unique cases in which completing the safety comments alone would not lead to a complete fix and a guarantee for correct and sound behavior. In these cases, it was necessary to make changes to the code as well to get a complete fix. 

Consider the example in Rust's locking interface depicted in Listing~\ref{listing:locking}. \textbf{\texttt{Lock<\textcolor{blue}{T}, B>}} implements Send and Sync when the underlying \textbf{\texttt{\textcolor{blue}{T}}} (the target of the Lock) implements Send (lines 2 and 6). Meanwhile, \textbf{\texttt{Guard <`\_, \textcolor{blue}{T}, B>}} only requires \textbf{\texttt{\textcolor{blue}{T}}} to be Sync in order to implement Sync (line 9). \textbf{\texttt{Guard::lock\_ref()}} returns a reference to the \textbf{\texttt{Lock<\textcolor{blue}{T}, B>}} stored in the \textbf{\texttt{Guard <`\_, \textcolor{blue}{T}, B>}} (lines 14-16). 

\begin{lstlisting}[float=t, caption={Snippet of Rust's locking interface.}, label={listing:locking}]
// SAFETY: `Lock` can be transferred across thread boundaries iff the data it protects can.
unsafe impl<T: ?Sized + Send, B: Backend> Send for Lock<T, B> {}

// SAFETY: `Lock` serialises the interior mutability it provides, so it is `Sync` as long as the
// data it protects is `Send`.
unsafe impl<T: ?Sized + Send, B: Backend> Sync for Lock<T, B> {}
...
// SAFETY: `Guard` is sync when the data protected by the lock is also sync.
unsafe impl<T: Sync + ?Sized, B: Backend> Sync for Guard<'_, T, B> {}

impl<'a, T: ?Sized, B: Backend> Guard<'a, T, B> {
    /// Returns the lock that this guard originates from.
    ....
     pub fn lock_ref(&self) -> &'a Lock<T, B> {
        self.lock
    }
    ...
}
\end{lstlisting}

This means that if \textbf{\texttt{\textcolor{blue}{T}}} is Sync but not Send, the following scenario is possible:
\begin{itemize}
\item Thread A: Creates a \textbf{\texttt{Lock<\textcolor{blue}{T}, B>}}. Because \textbf{\texttt{\textcolor{blue}{T}}} is not Send, \textbf{\texttt{Lock<\textcolor{blue}{T}, B>}} is not Sync. 
\item Thread A: Locks the mutex and gets a  \textbf{\texttt{Guard <`\_, \textcolor{blue}{T}, B>}}. Since \textbf{\texttt{\textcolor{blue}{T}}} is Sync, \textbf{\texttt{Guard <`\_, \textcolor{blue}{T}, B>}} is Sync. Thread A can now safely give a \textbf{\texttt{\&Guard <`\_, \textcolor{blue}{T}, B>}} to Thread B.
\item Thread B: Calls \textbf{\texttt{Guard::lock\_ref()}}. This returns a \textbf{\texttt{\&'a Lock<\textcolor{blue}{T}, B>}}.
Thread B now has a reference to the \code{Lock}, even though it is not Sync. This is unsound.
 \end{itemize}

\sname reported the safety assertion documenting the Sync implementation for \textbf{\texttt{Guard <`\_, \textcolor{blue}{T}, B>}} as having a Inc-SA flaw. But editing that comment alone cannot fix this issue. We would require an additional code change to ensure that \textbf{\texttt{Guard::lock\_ref()}} cannot be called if \textbf{\texttt{Lock<\textcolor{blue}{T}, B>}} is not Sync.

We reported this issue, and it was confirmed by the kernel developers. To patch this bug, we added a trait bound on the \textbf{\texttt{Guard::lock\_ref()}} function so that this method is available only when \textbf{\texttt{Lock<\textcolor{blue}{T}, B>}} implements Sync. This ensures that multiple threads cannot acquire a reference 
to the \textbf{\texttt{Lock<\textcolor{blue}{T}, B>}} if it is not Sync.

\subsection{Bugs Detected by Caller Analysis} \label{subsection:caller-analysis}

\begin{figure}
    \centering
    \includegraphics[clip, width=\linewidth]{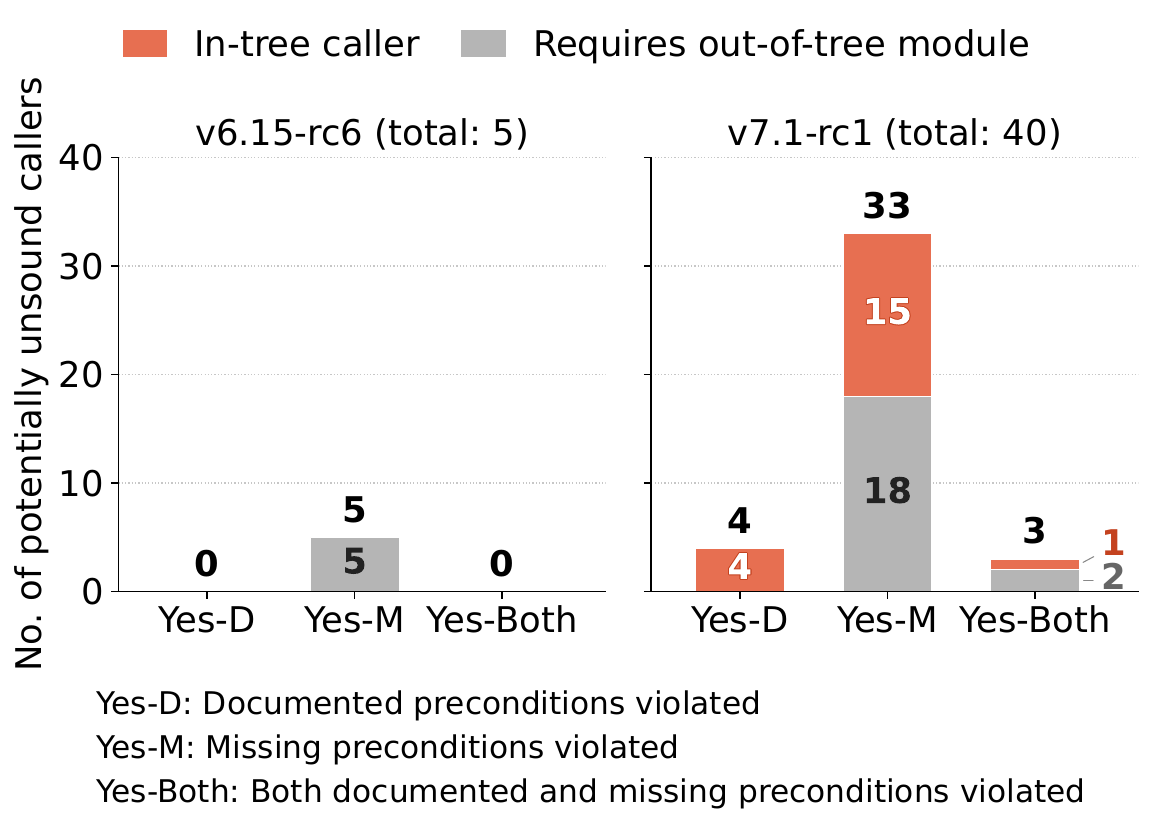}
    \caption{
    Results of the caller analysis
    }
    \label{fig:caller_analysis}
\end{figure}

The results of the Caller analysis is presented in Figure~\ref{fig:caller_analysis}. An in-tree caller indicates there is currently a caller in the kernel source that can violate the preconditions without requiring a separate kernel module to trigger. Requiring an out-of-tree-module indicates that while there may be a caller that could violate the preconditions, at present it would require a separate kernel module to trigger.
    
We find that most unsafe functions do not currently have an in-tree caller that could call the function in an unsound way. However, particularly in kernel version 7.1-rc1, we find that there are 20 unsafe functions with flawed preconditions that have in-tree callers that can violate their preconditions. Of these, 16 can be called while breaking the missing preconditions, compared to 5 that can be called while breaking the documented preconditions. This shows that for unsafe functions with Inc-SP flaws, there are more instances of callers that can violate requirements that are not explicitly documented compared to those that are documented. 

We detected a total of 9 soundness bugs through the Caller analysis. 6 of these overlapped with those found through the Consistency analysis. The remaining 3 were newly detected and were caused due to violations of missing preconditions. 

We also see that many of the unsafe functions with missing preconditions are either callable by public API or are directly available as public API, meaning that these functions are exported for use by out-of-tree kernel modules. These results are shown in Table~\ref{tab:public-api}. While these unsafe functions may be sound if used in a specific way, downstream users of these functions in kernel modules can easily invoke these functions in a way that breaks their preconditions, which can lead to undefined behavior. These APIs can be considered unsound.

\begin{table}
    \centering
    \small
    \renewcommand{\arraystretch}{1.0}
    \caption{Unsafe functions with missing preconditions that are public API}
    \begin{tabular}{|c|c|c|}
       \hline
         & v16.5-rc6 & v7.1-rc1 \\
        \hline
        Public API & 14 & 43\\
        \hline
        Not public API & 11 &  77\\
        \hline
        Total & 25 & 120\\
        \hline
    \end{tabular}
    \label{tab:public-api}
    
\end{table}

Finally, we observe that we have a greater number of potentially violating callers in the newer kernel v7.1-rc1 compared to kernel v6.15-rc6. We believe this is due to more users of unsafe APIs being added to the kernel, such as new drivers. This demonstrates the importance of ensuring complete safety documentation and fixing existing flawed safety comments.

\section{Effectiveness of \sname} \label{section:effectiveness}

Better safety documentation makes it easier for developers to understand and reason about unsafe code. We believe that \sname can be integrated with developers' workflows to assist them in reasoning about the safety comments and to find soundness bugs as they develop code. Such integration would require \sname to fulfill four criteria: high precision, high recall, low cost, and low execution time for a small number of comments.

To determine whether \sname can satisfy these requirements, we perform the following measurements. We first evaluate \sname's precision, using our manual analysis as the ground truth. Then we estimate the cost and time taken to analyze the kernel, as well as individual comments.

Finally, we attempt to measure \sname's recall. We are currently unaware of any available dataset with safety comments that are labeled as incomplete or not. Therefore, we create our own dataset by manually annotating a subset of comments from the kernel. This gives us our ground truth that we can compare \sname's performance against. We also compare \sname against the initial prompts we used, described in \S\ref{section:workflow}, for the same subset. This shows the tradeoff between false positives and false negatives. 

\subsection{Precision}

We find that \sname is reasonably precise and reports few false positives when it comes to detecting Inc-SP and Inc-SA flaws. Based on our available results, we report \sname's precision in Table~\ref{tab:precision}. Overall, we see that \sname has about 80\% precision.

\begin{table}
    \centering
    \small
    \renewcommand{\arraystretch}{1.2}
    \caption{Precision of \sname.}
    \begin{tabularx}{\linewidth}{|*{4}{>{\centering\arraybackslash}X|}}
        \hline
        & Detected by \sname & True positives & Precision (\%) \\
        \hline
        \multicolumn{4}{|l|}{\textbf{v16.5-rc6}} \\
        \hline
        Safety Assertions & 56 & 42 & 75.00\% \\
        \hline
        Safety Preconditions & 47 & 25 & 53.19\%\\
        \hline
        Traits & 5 & 5 & 100\%\\
        \hline

        \multicolumn{4}{|l|}{\textbf{v7.1-rc1}} \\
        \hline
        Safety Assertions & 230 & 196 & 85.22\%\\
        \hline
        Safety Preconditions & 139 & 120 & 86.33\%\\
        \hline
        Traits & 8 & 6 & 75\%\\
        \hline
        
        \textbf{Overall} & \textbf{485} & \textbf{394} & \textbf{81.23\% } \\
        \hline
        
    \end{tabularx}
    \label{tab:precision}
\end{table}

Evidently, there are instances where \sname did not correctly reason about the safety contract and whether the necessary conditions would be upheld. A major reason for this seems to be incomplete knowledge of certain kernel-specific mechanisms and Rust's internal workings.
Consider the example in Listing~\ref{listing:revocable}. It shows a snippet from the Rust code for revocable objects. The \code{Revocable} type wraps other types and allows access to them to be revoked. A \code{RevocableGuard} is held by users of the \code{Revocable} object to ensure that it is not revoked while the user is still using it. 

\sname reported that the safety precondition for the \code{revoke\_internal} function had an Inc-SP flaw. The comment states that ``callers must ensure that there are no more concurrent users of the revocable object.'' \sname reports that an additional precondition is required to state that \code{try\_access} and \code{revoke\_internal} are not called concurrently, further reporting that if both functions are called simultaneously, there is a possibility of a data race here since updates to the gate variable, \code{is\_available}, use relaxed ordering. This would mean that \code{revoke\_internal} could update the value of \code{is\_available} and revoke the object, but \code{try\_access} might see a stale value of \code{is\_available} and try to access the object, leading to use-after-free.

However, \code{try\_access} holds an RCU read-side guard (line 4) while accessing the revocable object, and \code{revoke\_internal} waits for an RCU grace period (line 21) before dropping it. The reported race cannot occur since accesses to the revocable object are further synchronized by RCU. Thus, we see that in a few cases \sname is not able to reason accurately about some safety comments.

\begin{lstlisting}[caption={Snippet of Rust's implementation of Revocable objects}, label={listing:revocable}]
impl<T> Revocable<T> {
...
    pub fn try_access(&self) -> Option<RevocableGuard<'_, T>> {
        let guard = rcu::read_lock();
        if self.is_available.load(Ordering::Relaxed) {
            // Since `self.is_available` is true, data is initialised and has to remain valid
            // because the RCU read side lock prevents it from being dropped.
            Some(RevocableGuard::new(self.data.get(), guard))
        } else {
            None
        }
    }

    /// # Safety
    ///
    /// Callers must ensure that there are no more concurrent users of the revocable object.
    unsafe fn revoke_internal<const SYNC: bool>(&self) {
        if self.is_available.swap(false, Ordering::Relaxed) {
            if SYNC {
                // SAFETY: Just an FFI call, there are no further requirements.
                unsafe { bindings::synchronize_rcu() };
            }

            // SAFETY: We know `self.data` is valid because only one CPU can succeed the
            // `compare_exchange` above that takes `is_available` from `true` to `false`.
            unsafe { drop_in_place(self.data.get()) };
        }
    }
    ...
}

\end{lstlisting}

With regard to the caller analysis, over the total of 145 unsafe functions we analyzed, \sname reported 62 unsafe functions as having potentially violating callers. From our manual verification, we found 17 false positives from this analysis, resulting in a precision of 72.58\% for this analysis.

\subsection{Cost and Time consumed}

We measure the cost in USD required to use \sname. We also measure the time consumed by both \sname's automated analyses as well as the manual steps performed.

\textbf{Cost and Time estimation for detecting incomplete comments.}
We use a ChatGPT subscription to gain access to the models. In order to estimate the cost of performing \sname's analysis for kernel version 7.1-rc1, we note the number of tokens used to analyze 10\% of the comments (273 comments) in that kernel version and estimate the cost using OpenAI's pricing chart. The details are available in Table~\ref{tab:tokens}. This experiment costed \$45.35. Therefore, a full kernel run can be estimated to cost about 454\$. On average, analyzing a single comment costs \$0.17.

\begin{table}
    \centering
    \small
    \renewcommand{\arraystretch}{1.1}
    \caption{Tokens consumed in analyzing 10\% of comments in kernel v7.1-rc1 using gpt-5.4}
    \begin{tabularx}{\linewidth}{|>{\centering\arraybackslash}X
                             |>{\centering\arraybackslash}X
                             |>{\centering\arraybackslash}X
                             |>{\centering\arraybackslash}X|}
       \hline
        Token Type & No. of Tokens & Pricing (per 1M tokens) & Cost\\
        \hline
        Cached Input Tokens & 47533952 & 0.25\$ & 11.88\$\\
        \hline 
        Uncached Input Tokens & 6826576 & 2.5\$ & 17.07\$\\
        \hline 
        Output Tokens & 1093184 & 15\$ & 16.40\$\\
        \hline
        \textbf{Total} & 55453712 & & \textbf{45.35\$} \\
        \hline
        
    \end{tabularx}
    \label{tab:tokens}
    
\end{table}

\begin{table}
    \centering
    \small
    \renewcommand{\arraystretch}{1.1}
    \caption{Tokens consumed in Caller analysis of kernel v7.1-rc1 using gpt-5.4}
    \begin{tabularx}{\linewidth}{|>{\centering\arraybackslash}X
                             |>{\centering\arraybackslash}X
                             |>{\centering\arraybackslash}X
                             |>{\centering\arraybackslash}X|}
       \hline
        Token Type & No. of Tokens & Pricing (per 1M tokens) & Cost\\
        \hline
        Cached Input Tokens & 63940864 & 0.25\$ & 15.99\$\\
        \hline 
        Uncached Input Tokens &	7283288 & 2.5\$ & 18.21\$\\
        \hline 
        Output Tokens & 997340 & 15\$ & 14.96\$\\
        \hline
        \textbf{Total} & 72221492 & & \textbf{49.15\$} \\
        \hline
        
    \end{tabularx}
    \label{tab:tokens-caller-analysis}
    
\end{table}

The time taken to run this experiment was 19021.09 seconds or 317.02 minutes. Therefore, a full kernel run is estimated to take about 52.8 hours. On average, analyzing a single comment takes 69.67 seconds.

\textbf{Cost and Time estimation for Caller analysis.}
We provide the cost breakdown of running the Caller analysis for kernel v7.1-rc1 using GPT-5.4 in Table~\ref{tab:tokens-caller-analysis}. This analysis was conducted for 120 unsafe functions and costed \$49.15 in total, meaning an average of about \$0.41 per unsafe function. Additionally, the time taken for this experiment was 16148.87 seconds or 269.15 minutes. So on average, analyzing a single function takes 2.24 minutes.

\textbf{Manual effort.}
Manual verification for all the safety comment analyses as well as the caller analysis took around 170 person-hours. On average, it takes about 20 minutes to verify a report.

\subsection{Recall} \label{subsection:recall}

\begin{figure*}[t]
    \centering
    \includegraphics[width=\textwidth]{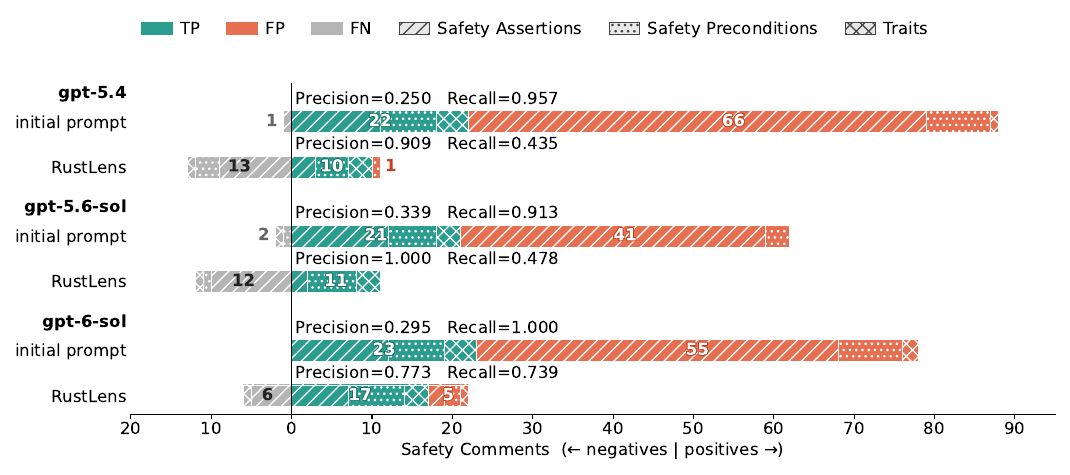}
    \caption{Comparison with ground truth. TP = true positives, FP = false positives, FN = false negatives.}
    \label{fig:ground_truth_all}
\end{figure*}

We do not have the ground truth of all flawed safety comments available to present complete results on the false negatives for the results of \sname. We also could not find any dataset with safety comments labeled incomplete or complete. Therefore, we create our own dataset to evaluate \sname. We collect a subset of 100 safety assertions from unsafe blocks in the \code{KVec} and \code{RBTree} implementations of kernel version 6.15-rc6. We also collect 20 safety preconditions from various files including \code{KVec}, \code{KBox}, \code{RBTree}, \code{str}, and \code{Page} implementations from the same kernel. Finally, we collect 7 traits from \code{Workqueue} and \code{HrTimer} implementations. We manually annotate these comments based on whether or not they feasibly justify the reason why the associated unsafe block/function/trait is sound. This provides the ground truth against which we can evaluate our approach. We then compare the results of \sname with various models and against our initial naive prompt. The results are shown in Figure~\ref{fig:ground_truth_all}. The sample of safety comments we collected represents 11.11\% of the total number of comments in kernel v6.15-rc6. We try to keep the sample representative of the proportion of different types of comments from that kernel.

From this experiment, we see that with GPT-6-Sol, \sname's recall is 73.9\%. With GPT-5.4, \sname's recall is 43.5\%, which is acceptable and offers a lower-cost baseline option.

Although \sname's recall is good, we note that false negatives still exist. One of the possible reasons for these false negatives is a lack of context. We observe in certain cases that when dealing with unsafe functions that are not defined in the provided source, the LLM cannot accurately reason about whether their preconditions are met. For example, some of the unsafe blocks we tested used unsafe functions from Rust's core library, and these preconditions are not available in the kernel source. Additionally, knowledge of all the necessary conditions required for unsafe code to be considered sound could help guide the LLM in determining which conditions are not explicitly satisfied. However, this is not trivial, especially in complex, concurrent environments like the kernel.

Unfortunately, we could not perform a similar evaluation for the caller analysis. Finding the ground truth among the several possible callers of unsafe functions in the kernel is infeasible to perform manually. 

Overall, we see that \sname has a high precision, high recall, low cost per comment, and low execution time per comment. Thus, we believe that \sname could feasibly be integrated with developers' workflows to help them write complete safety documentation.

\subsection{Comparison with initial prompt}
\label{subsection:initial-prompt}

To understand how our harness compares to the naive initial prompt we used, discussed in \ref{section:workflow}, we compare the results \sname's results against those obtained from using the initial prompt on the same sample.

As seen in Fig~\ref{fig:ground_truth_all}, we observe that the naive prompt can detect most of the true positives. However, it also generates a large number of false positives. The number of false positives remains high even while using newer models. This makes the initial prompts' results difficult to manually analyze, especially at scale. We decided to prioritize precision over recall in order to increase the reliability of the tool's results and reduce the manual effort necessary to verify reports.

\section{Future Work} \label{section:future-work}

\textbf{Reducing false negatives:} We have some ideas to further reduce false negatives. As mentioned previously, providing additional context to the LLM, such as the preconditions that need to be satisfied, could help improve recall even more. Another approach would be to include few-shot examples of how one would manually analyze the comments for completeness. This could help guide the LLM to better reason about the comments and their safety.

\textbf{Automating Consistency Analysis:} Although we currently manually perform the analysis to determine if a code fix is necessary in addition to a comment fix to detect soundness bugs, we believe this step can be automated. We intend to update our LLM harness to perform this analysis with high accuracy. This would reduce the amount of manual effort necessary to detect bugs. We do however note that manual verification will likely still be necessary to confirm reported bugs.

\section{Related Work} \label{section:related-work}

Evans et al. \cite{evans2020rust} perform a large-scale empirical study to explore how software developers are using unsafe Rust in real-world Rust libraries and applications. They find that over half of Rust crates use unsafe Rust if dependencies are considered. This widespread presence of unsafe code shows the importance of documenting it with clear safety comments, so that developers can reason about safety guarantees and potential risks.

Hongyu Li et al. \cite{li2024empirical} and Zhaofeng Li et al. \cite{li2024rust} study the present state of Rust in the Linux kernel. They find that re-implementing parts of the kernel in Rust can eliminate a significant fraction of vulnerabilities that are currently present in device drivers. However, vulnerabilities that are undetectable by the Rust compiler remain. 

\textbf{Detecting code-comment inconsistencies: }
There have been several works on detecting inconsistencies between code and comments in other languages \cite{wen2019large, tan2012tcomment, rabbi2020deep, panthaplackel2021deep, zhang2024leveraging}. Zhang et al. \cite{zhang2024leveraging, zhang2026rustc4++} specifically attempt to identify such inconsistencies in Rust code, with the assistance of large language models. Their work focuses on detecting inconsistencies in comments that document panic conditions. In contrast, \sname can find code-comment inconsistencies more generally. RustGTC \cite{zhang2026rustgtc} uses API comments to guide test generation to detect code-comment inconsistencies. It generates unit tests around documented parameter boundaries and is unlikely to uncover more complex issues such as concurrency bugs and Rust aliasing violations. It also cannot uncover inconsistencies in assertion comments. Culpa \cite{chenculpa} uses the violation of safety requirements of unsafe Rust code as a detector to find memory-safety bugs. Culpa assumes that the requirements documented in unsafe functions are correct and complete. \sname, on the other hand, works complementarily to Culpa by revealing flaws in the comments. `R \cite{ouyang2021prime} tests Rust-doc examples against code to find inconsistencies. It can flag documentation as being incomplete on the basis of not having examples, but it does not check the text of the documentation against the code as \sname does.

\textbf{Bug detection in Rust: }
Several tools can be used to detect bugs in Rust code.
Miri \cite{jung2026miri} is used to detect undefined behavior. However, it cannot analyze foreign functions and is not designed to deal with low-level code as in the kernel. ERASan \cite{min2024erasan}, RustSan \cite{cho2024rustsan}, LiteRSan \cite{xia2025litersan}, and SafeFFI \cite{braunsdorf2025safeffi} are sanitizers designed to catch memory errors. They cannot detect other types of undefined behavior and are also not designed to work on the kernel. Rudra \cite{bae2021rudra} uses static analysis to detect specific unsafe code bug patterns. MiriLLI\cite{mccormack2024study} combines the Miri interpreter with an LLVM interpreter to detect undefined behavior across foreign function boundaries. MiriLLI found several instances of undefined behaviour arising from unsafe interactions at FFI boundaries. However, MiriLLI is also not designed to work with the kernel.

\textbf{Verifying correctness of Rust code: }
There have also been several works that focus on verifying properties of Rust code. Aeneas \cite{ho2022aeneas}, RustHorn \cite{matsushita2020rusthorn}, Prusti \cite{astrauskas2022prusti}, Smack \cite{baranowski2018verifying} and Creusot \cite{denis2022creusot} aim to verify functional correctness properties of Rust code. RustBelt \cite{jung2017rustbelt} provides a formal safety proof for a language representing a realistic subset of Rust and lays the groundwork for verifying safety properties of unsafe code. RustHornBelt \cite{matsushita2022rusthornbelt}, Kani \cite{delmas2026kanimodelcheckerrust}, and Verus \cite{lattuada2023verus} aim to verify both function correctness and safety properties. Flux \cite{lehmann2023flux} and RefinedRust \cite{gaher2024refinedrust} aim to verify invariants of types in Rust.

\textbf{Categorizing and standardizing safety comments: }
There have also been efforts towards standardizing safety comments to ensure correctness and consistency. For example, the Linux kernel and the Rust standard library have specified coding guidelines on how safety reasoning should be documented \cite{kernel-rust-coding-guidelines, stdlib-rust-coding-guidelines}. Within Linux, improving the standardization of safety comments remains an ongoing effort \cite{introduce-the-rust-safety-standard}.  Mohan Cui et al. \cite{cui2024unsafe} develop a taxonomy of safety comments based on 19 safety properties found in safety documentation from the Rust standard library. Zihao Rao et al. \cite{rao2026annotatingauditingsafetyproperties}  introduce another taxonomy of 21 safety tags and propose audit rules that use these tags to check the consistency of API safety documentation using a static linter. Note that this requires unsafe code to be annotated with these tags. In contrast, in our work, we aim to detect inconsistencies and flaws without requiring additional annotations.

\textbf{Preserving Rust safety guarantees in FFI settings: }
Galeed \cite{rivera2021keeping}, PKRU-safe \cite{kirth2022pkru}, TRust \cite{bang2023trust}, and Sandcrust \cite{lamowski2017sandcrust}  all aim to preserve Rust's safety guarantees when integrating with unsafe code, such as FFI libraries or unsafe Rust blocks. Sandcrust protects safe Rust by sandboxing unsafe C libraries in separate processes, thus preventing memory corruption from violating Rust's guarantees. Galeed enforces isolation within the same process using Intel MPK to protect the Rust heap. PKRU-safe uses dynamic data flow profiling and developer-provided annotations to enforce heap isolation using MPK. TRust focuses on heap and stack isolation, using points-to and value-flow analyses to identify boundaries, then combining software fault isolation and MPK to quarantine both unsafe Rust and external libraries.

\section{Conclusion}
Rust has become a permanent part of the Linux kernel due to its memory safety guarantees. However, these guarantees apply only to safe Rust code, while unsafe Rust is commonly used in the kernel. To help reason about safety, developers write down necessary conditions and justifications for why unsafe code cannot lead to undefined behavior in the form of safety comments.

In this work, we presented our insight: that mismatches between code and the safety comments could be indicative of unsoundness. We then presented \sname, an LLM harness to detect flawed safety comments and their resulting soundness bugs. We used \sname on R4L code, analyzing a total of 3729 comments, leading to the detection of 391 flawed comments. We also discovered that several unsafe functions that are public API have insufficient safety documentation, which could mislead developers, potentially leading to unsoundness and memory-safety issues in the future. Moreover, with the help of \sname, we also found 26 soundness bugs in the kernel. Due to \sname's low cost, high precision, and high recall, we believe it could be useful for developers to integrate it into their workflow to assist them in detecting flaws in their safety comments and their resulting soundness bugs early on.

\section*{Acknowledgements}

This work was supported in part by NSF Awards \#2247880, \#2247881, \#2452292, \#2614518 and DARPA under Agreement No. FA8750-24-2-0002.

\bibliographystyle{IEEEtran}
\bibliography{refs}

\appendices

\section{Categorization of Safety Comments} \label{section:appendix_a}

\subsection{Safety Preconditions}

We observe the following types of safety preconditions. We also include examples here.

\begin{itemize}
\item \textbf{Valid Pointer:}
These comments require that raw pointers passed as arguments to an unsafe function are valid. In this context, valid means that the pointer needs to be non-null, properly aligned, and not dangling.

\begin{mybox2}{Example:}
    `self\_ptr` must be a valid pointer to `Self`
\end{mybox2}

\item \textbf{Initialized:}
These comments require that certain memory regions are properly initialized before use.

\begin{mybox2}{Example:}
    Callers must ensure that the value inside of `b` is in an initialized state
\end{mybox2}

\item \textbf{Control over Execution Flow:}
These comments require that functions or closures are invoked in a specific way.

\begin{mybox2}{Example:}
    The provided pointer must have been returned by a previous call to [`into\_foreign`], and it
    must not be passed to `from\_foreign` more than once.
\end{mybox2}

\item\textbf{Variable in Set of Values:} These comments constrain the arguments that may be passed to an unsafe function. They define the acceptable values for some arguments. This can also include the required reference counts for certain objects.

\begin{mybox2}{Example:}
  `errno` must be within error code range (i.e. `>= -MAX\_ERRNO \&\& < 0`).
\end{mybox2}

\item \textbf{Pinned Memory:}
These comments require that certain objects be pinned. This means they should not be moved from the memory location they are at.

\begin{mybox2}{Example:}
    `slot` will not move until it is dropped, i.e. it will be pinned.
\end{mybox2}

\item \textbf{Castable Variable:}
These comments require that a variable of one type must be able to be cast to another type correctly.

\begin{mybox2}{Example:}
`*mut U` must be castable to `*mut T` and any value of type `T` written through such a pointer must result in a valid `U`.
\end{mybox2}

\item \textbf{Exclusive Trait:}
These state that only a specific module is allowed to use a particular trait
\begin{mybox2}{Example:}
Only the `init` module is allowed to use this trait.
\end{mybox2}

\item \textbf{Dropping Requirement:}
These state requirements for a how a certain object should be dropped
\begin{mybox2}{Example:}
    It is the callers responsibility that `self` will only get dropped if the pointee of `ptr`:\\
    - has not been dropped,\\
    - is not accessible by any other means,\\
    - will not be dropped by any other means.\\
\end{mybox2}

\item \textbf{Synchronization:}
 These comments state requirements for certain accesses to be synchronized by the caller of the function. A special case of this is when the caller is a C function. In this case, synchronization for certain operations depends on the C-side of the kernel.

\begin{mybox2}{Example:}
    Callers must ensure that this call does not race with a write to the same page that
    overlaps with this read.
\end{mybox2}

\item \textbf{Lifetime Guarantee:}
These comments indicate that the caller of a function is responsible for ensuring that parameters passed to the unsafe function live for a specified duration of time.

\begin{mybox2}{Example:}
    The caller must ensure that `ptr` is valid for writing and remains valid for the lifetime
    of the returned reference.
\end{mybox2}

\item \textbf{Pointer Guarantee:}
These state guarantees that are required regarding a specific pointer, such as non-dangling, aligned, non-null, dangling, or dereferenceable.
\begin{mybox2}{Example:}
The caller must ensure that the provided raw pointer is not dangling.
\end{mybox2}

\item \textbf{Transmutability:}
These comments require that a specific type must be safe to transmute to another type.
\begin{mybox2}{Example:}
Self` is layout-compatible with [`RawDeviceId::RawType`]; i.e. it's safe to transmute to `RawDeviceId`.
\end{mybox2}

\item \textbf{Matching memory layout:}
These comments require that two types must have the same memory layout.
\begin{mybox2}{Example:}
`layout` must match the `Layout` the allocation has been created with.
\end{mybox2}

\item \textbf{Ownership:}
These comments indicate that the caller of a function must pass ownership of some parameters passed to the function.

\begin{mybox2}{Example:}
    The pointer is valid, and has ownership over the page.
\end{mybox2}

\item \textbf{No Interior Mutability:}
These comments state that a specific object must not be mutated through an immutable reference.
\begin{mybox2}{Example:}
This type must not have interior mutability.
\end{mybox2}

\item \textbf{Live Allocation:}
These comments require that an allocation must remain allocated and valid for the required lifetime. 
\begin{mybox2}{Example:}
`this` must point to a live allocation of at least the size of `Self`.
\end{mybox2}

\item \textbf{Mutable Borrow:}
These comments explicitly state the requirement that there must not be multiple mutable borrows to the same object 
\begin{mybox2}{Example:}
    Callers must ensure the following for the lifetime of the returned [`ArcBorrow`] instance:\\
    1. That `inner` remains valid;\\
    2. That no mutable references to `inner` are created.

\end{mybox2}

\item \textbf{IO Mapped Memory:}
These comments state that valid I/O-mapped memory must be available.
\begin{mybox2}{Example:}
Callers must ensure that `addr` is the start of a valid I/O mapped memory region of size 'maxsize`.
\end{mybox2}

\item \textbf{Disjoint Allocation:}
These comments state that certain memory allocations must not overlap.

\end{itemize}

Note that not all safety preconditions fall neatly into the subcategories outlined above. However, we can think of these subcategories as commonly recurring patterns in the safety preconditions.

\subsection{Invariants}

We observe the following types of invariants. We also include examples here.

\begin{itemize}
    \item \textbf{Valid Pointer:} This type of invariant indicates that a specific field must store a valid pointer. In this context, "valid" means that the pointer must be non-null, properly aligned, and not dangling.

\begin{mybox2}{Example:}
`self.0` is a valid [`struct request`] created by the C portion of the kernel.
\end{mybox2}

    \item \textbf{Initialized:} These invariants require that certain fields are properly initialized before use.

\begin{mybox2}{Example:}
`self.0` always holds a valid pointer to an initialized and registered [`struct faux\_device`].
\end{mybox2}

\item \textbf{Control Flow:} These invariants specify that the values of some fields must be assigned by invoking functions or closures in some specific way.

\begin{mybox2}{Example:}
`self.timer` is initialized by `bindings::hrtimer\_setup`.
\end{mybox2}

\item \textbf{Variable in Set of Values:} These invariants constrain the values that certain fields of a type may hold. They define the acceptable values for some fields of the type.

\begin{mybox2}{Example:}
The `inner` value is in the range from 0 to `KTIME\_MAX`.
\end{mybox2}

\item \textbf{Pinned Memory:}
These comments require that certain objects be pinned. This means they should not be moved from the memory location they are at.
\begin{mybox2}{Example:}
The object pointed to by [`Arc`] is always pinned.
\end{mybox2}

\item \textbf{Synchronization:} This type of invariant indicates synchronization requirements that must be met to access objects of the type safely, e.g., holding certain locks.

 \begin{mybox2}{Example:}
 The RCU read side lock is actually held while instances of this guard exist.
\end{mybox2}

\item \textbf{Lifetime Guarantee:}
These comments indicate that the caller of a function is responsible for ensuring that parameters passed to the unsafe function live for a specified duration of time.
\begin{mybox2}{Example:}
For the lifetime of an instance of [`CoherentAllocation`], the `cpu\_addr` is a valid pointer
to an allocated region of consistent memory and `dma\_handle` is the DMA address base of
the region.
\end{mybox2}

\item \textbf{Pointer Guarantee:}
These state guarantees that are required regarding a specific pointer, such as non-dangling, aligned, non-null, dangling, or dereferenceable.
\begin{mybox2}{Example:}
`self.ptr` is always properly aligned and either points to memory allocated with `A` or, for zero-sized types, is a dangling, well-aligned pointer.
\end{mybox2}

\item \textbf{Ownership Guarantee:} These invariants specify ownership requirements for particular fields within a type.

\begin{mybox2}{Example:}
The pointer is valid, and has ownership over the instance of `struct firmware`.
\end{mybox2}

\item \textbf{Live Allocation:}
These comments require that an allocation must remain allocated and valid for the required lifetime. 
\begin{mybox2}{Example:}
     Instances of this type are always refcounted, that is, a call to `get\_task\_struct` ensures that the allocation remains valid at least until the matching call to `put\_task\_struct`.
\end{mybox2}

\item \textbf{IO Mapped Memory:}
These comments state that valid I/O-mapped memory must be available.
\begin{mybox2}{Example:}
 `addr` is the start and `maxsize` the length of valid I/O mapped memory region of size `maxsize`.
\end{mybox2}

Note that not all invariants fall neatly into the subcategories outlined above. However, we can think of these subcategories as commonly recurring patterns in the invariants.
    
\end{itemize}

\end{document}